\documentclass[reprint,superscriptaddress,amsmath,amssymb,aps,pra,longbibliography]{revtex4-2}
\usepackage[T1]{fontenc}
\usepackage[utf8]{inputenc}
\usepackage{textcomp}
\usepackage{graphicx}
\usepackage{bm}
\usepackage{booktabs}
\usepackage{placeins}
\usepackage{xcolor}
\usepackage[hidelinks]{hyperref}
\graphicspath{{Figures/}}
\AtBeginDocument{\setlength{\parskip}{0.5\baselineskip}\setlength{\parindent}{1em}}

\begin{document}
\raggedbottom
\title{Unlocking thin-film silicon nitride for high-power, high-efficiency soliton microcombs}
\makeatletter
\let\sharedauthors@doauthor\doauthor
\def\doauthor#1#2#3{%
  \def\sharedauthors@name{#1}%
  \def\sharedauthors@equalname{Yi Zheng}%
  \ifx\sharedauthors@name\sharedauthors@equalname
    \sharedauthors@doauthor{#1}{#2}{%
      #3\comma@space
      \frontmatter@footnotemark{1}
    }%
  \else
    \sharedauthors@doauthor{#1}{#2}{#3}%
  \fi
}
\makeatother

\author{Haoyang Tan}
\altaffiliation{These authors contributed equally.}
\affiliation{DTU Electro, Department of Electrical and Photonics Engineering, Technical University of Denmark, DK-2800 Kgs. Lyngby, Denmark}
\author{Yi Zheng}
\email{yizhen@dtu.dk}
\affiliation{DTU Electro, Department of Electrical and Photonics Engineering, Technical University of Denmark, DK-2800 Kgs. Lyngby, Denmark}
\affiliation{AURORIC ApS, DK-4000 Roskilde, Denmark}
\author{Yang Liu}
\affiliation{DTU Electro, Department of Electrical and Photonics Engineering, Technical University of Denmark, DK-2800 Kgs. Lyngby, Denmark}
\author{Kresten Yvind}
\affiliation{DTU Electro, Department of Electrical and Photonics Engineering, Technical University of Denmark, DK-2800 Kgs. Lyngby, Denmark}
\affiliation{AURORIC ApS, DK-4000 Roskilde, Denmark}
\author{Minhao Pu}
\email{mipu@dtu.dk}
\affiliation{DTU Electro, Department of Electrical and Photonics Engineering, Technical University of Denmark, DK-2800 Kgs. Lyngby, Denmark}
\affiliation{AURORIC ApS, DK-4000 Roskilde, Denmark}

\begin{abstract}
Thin-film silicon nitride (SiN) offers ultralow optical loss, scalable fabrication, and broad opportunities for integrated passive and active photonics, yet its moderate optical confinement presents challenges for dissipative Kerr soliton (DKS) microcombs, including Raman--Kerr competition and normal waveguide dispersion. Here, we overcome these limitations using chirped-Bragg-grating Fabry--Pérot microresonators that decouple nonlinear cavity engineering from the waveguide geometry. Engineering the amplitude and phase responses of the Bragg mirrors suppresses competing Raman oscillation and converts the normal waveguide dispersion into large anomalous cavity dispersion, while an asymmetric mirror configuration provides strong output coupling for efficient comb extraction. Together with intrinsic quality factors on the order of \(10^7\), these engineered cavity properties enable single DKS generation with simultaneously high comb power and conversion efficiency. We achieve more than 100 mW of comb power with a pump-to-comb conversion efficiency exceeding 80\%, representing the highest reported efficiency for a single DKS in an integrated microresonator. At higher pump power, the same device reaches 235 mW of comb power with 62.5\% efficiency. The engineered cavity further enables direct and deterministic access to a single DKS, simplifying soliton initiation for practical operation. Our approach unlocks thin-film SiN for high-power, high-efficiency soliton microcombs while preserving its advantages for scalable passive and active photonic integration.
\end{abstract}
\maketitle
\section{Introduction}
\label{sec:intro}

Soliton microcombs provide mutually coherent, equally spaced optical carriers from a single continuous-wave (CW) pump and are attractive sources for wavelength-division-multiplexed links \cite{Marin-Palomo2017Microresonator-basedCommunications,Rizzo2023MassivelyLink}, parallel photonic computing \cite{Feldmann2021ParallelCore}, metrology \cite{Udem2002OpticalMetrology} and spectroscopy \cite{Suh2016MicroresonatorSpectroscopy}. Scaling these applications requires efficient, powerful comb sources, with particular advantages when the comb source can share the same photonic layer used to route and process its lines. Thin-film silicon nitride (SiN) is particularly attractive for such integration, combining ultralow propagation loss \cite{Bose2024Anneal-freePhotonics,Puckett2021422Linewidth}, wafer-scale foundry fabrication \cite{Zhang2024300-nm-thickProduction} and heterogeneous integration with lasers \cite{OpdeBeeck2020HeterogeneousPrinting,Xiang2021High-performancePhotonics} and electro-optic devices \cite{Churaev2023APlatform}. Despite substantial progress in thin-film SiN, high-power, high-efficiency dissipative Kerr soliton (DKS) microcombs have yet to be demonstrated on this platform.

The moderate optical confinement of thin-film SiN offers important advantages for both passive and active photonics \cite{xiang2022silicon}. Here, thin-film SiN refers to films sufficiently thin to avoid the stress-management techniques \cite{Luke2013OvercomingResonators, Pfeiffer2016PhotonicPhotonics} required for thicker SiN. Whereas the stronger optical confinement of thick SiN facilitates the anomalous dispersion engineering widely used for DKS generation \cite{Brasch2016PhotonicRadiation,Luke2013OvercomingResonators,Pfeiffer2016PhotonicPhotonics,Liu2021High-yieldCircuits}, the more moderate confinement of thin-film SiN relaxes the fabrication requirements for achieving low scattering loss \cite{bauters2011ultra, Puckett2021422Linewidth}. This has enabled long low-loss waveguides for gyroscopes \cite{Gundavarapu2018InterferometricCoil} and microresonators with ultrahigh quality factors ($Q$) for narrow-linewidth lasers \cite{Jin2021Hertz-linewidthMicroresonators}. $Q$s exceeding \(10^8\) have been demonstrated \cite{Puckett2021422Linewidth}, making thin-film SiN particularly attractive for resonantly enhanced nonlinear processes. The reduced core thickness also lowers the implantation energy required for rare-earth doping, facilitating wafer-scale ion implantation and providing a route toward monolithic integration of optical gain \cite{Ji2026Wafer-scaleLasers}. The same moderate confinement, however, increases the optical-mode overlap with the silica cladding conventionally used in foundry SiN processes. Despite the weak Raman gain of silica \cite{GarciaColeto2025ExtractingWaveguides}, the combination of increased modal overlap and ultrahigh cavity $Q$ can enable stimulated Raman oscillation to compete with or even precede Kerr parametric oscillation \cite{Zheng2026SiliconLasers,Pal2026HybridCircuits,Shitikov2025StokesMicroresonators}.

Raman--Kerr competition has motivated a range of Raman-suppression strategies in nonlinear microresonators. In strongly Raman-active crystalline platforms \cite{Rong2005Raman, Latawiec2015Raman, Liu2018IntegratedCombs, zhao2023widely}, Raman oscillation has been mitigated through crystal orientation and mode polarization \cite{Nie2025SolitonMicroresonators}, wavelength-selective dissipation engineering \cite{Gong2020PhotonicMedia,Song2024Octave-spanningMicroresonators}, and spectral filtering \cite{Song2026RamanFiltering}. Fabry--Pérot (FP) microresonators offer another approach through engineering the amplitude response of their Bragg mirrors. In thin-film lithium niobate, the finite reflection band of FP Bragg mirrors excludes resonant feedback at Raman-shifted frequencies while retaining cavity enhancement around the pump, thereby suppressing stimulated Raman oscillation \cite{Hwang2026Electro-opticMicro-resonator, Zhan2026Generation}. Bragg-mirror amplitude engineering therefore provides a direct means of controlling Raman feedback in a nonlinear resonator.

A separate challenge in thin-film SiN is dispersion. Thin-film SiN waveguides exhibit normal dispersion at telecommunication wavelengths for practical cross-sections, whereas DKSs require anomalous cavity dispersion. Coupled microresonators can overcome this constraint through hybridized cavity modes and have enabled coherent comb generation \cite{Kim2017DispersionMicroresonators} and soliton generation \cite{Yuan2023SolitonMicroresonators,Liu2025Near-visibleRates,Ji2026High-EfficiencyPlatform} in normally dispersive SiN. FP microresonators provide a complementary approach through engineering the phase response of their Bragg mirrors \cite{Yu2019Photonic-Crystal-ReflectorCombs}. Phase-engineered FP microresonators have enabled strong anomalous-dispersion engineering and soliton-comb generation in thick SiN \cite{Wildi2023DissipativeMicroresonators,Cheng2026Communication-readyMicroresonators} and GaP \cite{Nardi2024IntegratedGeneration}. Beyond enabling DKS formation, simultaneously achieving high comb power and high conversion efficiency (CE) requires large anomalous cavity dispersion together with strong output coupling from a low-loss resonator. Conventional CW-pumped single DKSs in microring resonators typically convert only a small fraction of the pump \cite{Yang2024EfficientCombs}, while recent coupled-resonator and multi-mode resonator designs improved pump utilization and conversion efficiency through engineered mode interactions \cite{Helgason2023SurpassingMicrocombs,liu2025breaking, Zhu2026Power-efficientMicroresonators}, but at comparatively low comb powers. These considerations motivate a cavity architecture in thin-film SiN that combines a high intrinsic $Q$ with control of Raman feedback, cavity dispersion, and output coupling.

Here, we combine Bragg-mirror amplitude and phase engineering with asymmetric cavity coupling in chirped-Bragg-grating Fabry--P\'erot (CBG--FP) microresonators to realize high-power, high-efficiency DKS microcombs in thin-film SiN. The finite reflection bandwidth suppresses competing Raman oscillation, while the reflection phase reverses the normal waveguide dispersion to provide the large anomalous cavity dispersion required for efficient, high-power operation. The asymmetric FP configuration allows the two Bragg mirrors to serve different functions: a highly reflecting end mirror minimizes mirror loss, whereas the output mirror provides strong external coupling for efficient comb extraction. Together with intrinsic quality factors on the order of \(10^7\), these mirror-engineered cavity properties enable single-DKS generation with simultaneously high comb power and high CE. We achieve more than 100~mW of on-chip comb power with a pump-excluded pump-to-comb CE exceeding 80\% (on-chip), representing the highest reported efficiency for a CW-driven single DKS in an integrated microresonator to the best of our knowledge. At higher pump power, the same device generates 235~mW of comb power with 62.5\% efficiency. The engineered cavity also enables direct and deterministic access to a single DKS, simplifying soliton initiation and improving operational robustness. These results establish thin-film SiN as a platform for high-power, high-efficiency soliton microcombs while retaining its advantages of ultralow loss, simplified fabrication, and integration with passive and active photonic functions.

\section{Principle}
\label{sec:principle}

\begin{figure*}[t]
\centering\includegraphics[width=\linewidth]{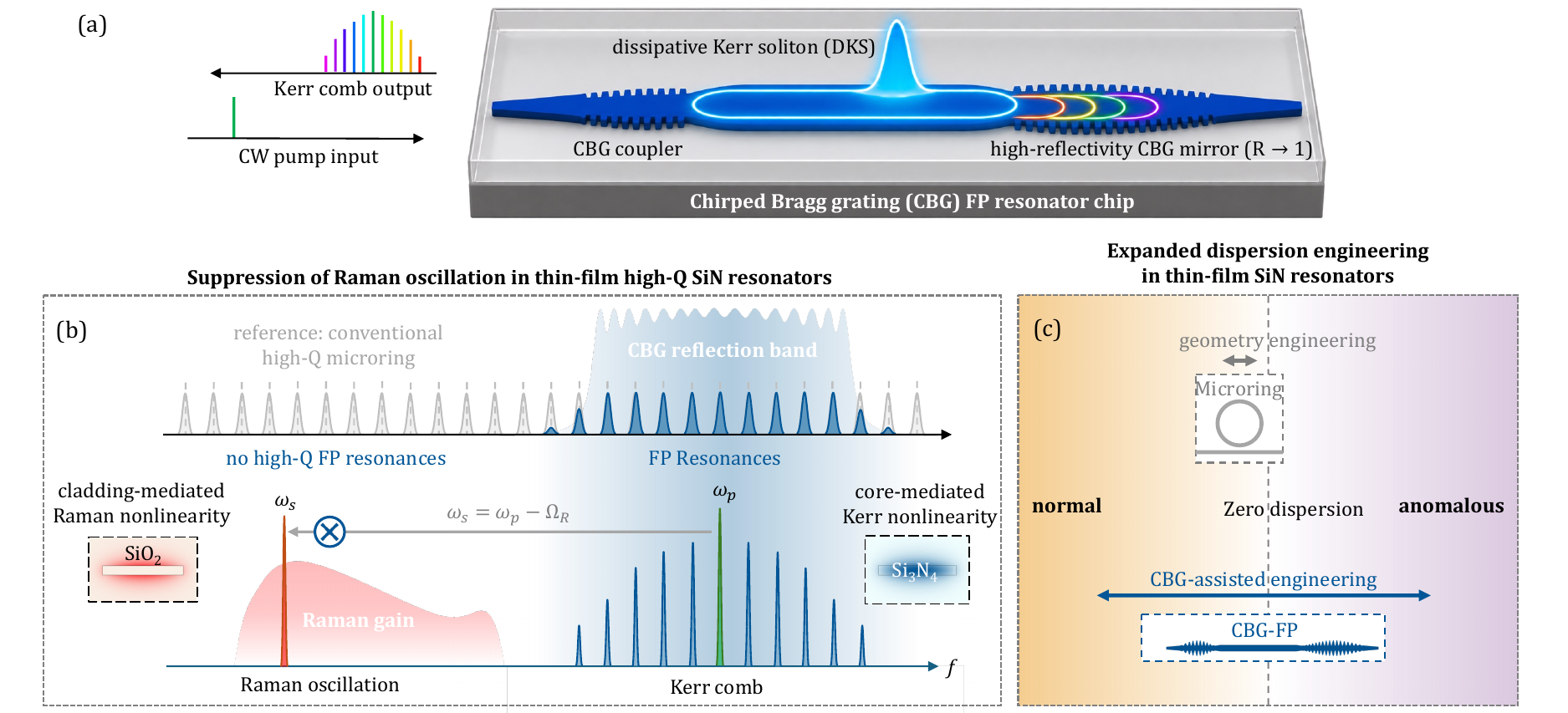}
\caption{CBG--FP resonators for high-power and high-efficiency Kerr soliton generation in thin-film SiN enabled by Raman suppression and cavity dispersion engineering. (a) Concept of the asymmetric CBG--FP resonator, comprising a partially transmitting input--output grating and a high-reflectivity end mirror. Pump injection and reflected comb collection share the same port. (b) The CBG reflection band confines high-$Q$ FP feedback around the pump and excludes the targeted silica Raman Stokes frequency, suppressing competing Raman oscillation while retaining cavity enhancement for Kerr-comb generation. (c) Mirror-phase engineering extends the accessible cavity dispersion beyond the normal-dispersion range available through waveguide geometry alone in thin-film SiN, enabling strongly normal or anomalous effective cavity dispersion.}
\label{fig:concept}
\end{figure*}

The CBG--FP resonator consists of a uniform SiN waveguide
terminated by two chirped Bragg mirrors (Fig.~\ref{fig:concept}(a)). A partially
transmitting mirror couples the pump in and the comb out in
reflection, while a high-reflectivity mirror closes the opposite
end. The complex reflection coefficient of each mirror can be
written as $r_j(\omega)=\sqrt{R_j(\omega)}e^{i\phi_j(\omega)}$,
where $R_j(\omega)$ and $\phi_j(\omega)$ are the power
reflectivity and reflection phase, respectively, and $j=1,2$
labels the two mirrors. Engineering the reflectivity spectra
controls resonant feedback and output coupling, while engineering
the reflection phases provides additional control of cavity
dispersion. These amplitude and phase responses provide largely
independent design knobs for tailoring Raman feedback, dispersion,
and extraction in a single resonator.

\textbf{Bragg-mirror amplitude engineering for Raman suppression.} Optical-mode overlap with the silica cladding enables Raman gain in thin-film SiN waveguides. Although this gain is weak, high-\(Q\) resonant enhancement can allow stimulated Raman oscillation to compete with Kerr-comb generation \cite{Zheng2026SiliconLasers}. The gray resonances in Fig.~\ref{fig:concept}(b) illustrate a conventional microring whose resonance spectrum covers the Raman-active region. A Stokes resonance near \(\omega_{\mathrm{s}}=\omega_{\mathrm{p}}-\Omega_{\mathrm{R}}\), where the silica Raman gain peaks at \(\Omega_{\mathrm{R}}/(2\pi)\approx13\,\mathrm{THz}\) \cite{Hollenbeck2002}, can therefore provide feedback for Raman oscillation \cite{Zheng2026SiliconLasers, Spillane2002Ultralow-thresholdMicrocavity}.

Bragg-mirror amplitude engineering shapes the frequency-dependent power reflectivities \(R_1(\omega)\) and \(R_2(\omega)\) to retain strong feedback around the pump while reducing feedback near the Raman gain maximum. The blue background in Fig.~\ref{fig:concept}(b) indicates the engineered CBG reflection band, within which high-\(Q\) FP feedback is concentrated, as illustrated by the blue resonances. Placing the red-shaded Raman gain outside this band reduces resonant enhancement of the competing Stokes field and raises its oscillation threshold.

The central grating period positions the reflection band through the approximate local Bragg condition \(\lambda_{\mathrm{B}}(z)\approx2n_{\mathrm{eff}}(\lambda_{\mathrm{B}})\Lambda(z)\), where $z$ is the longitudinal coordinate along the grating. For a linear chirp over length $L_{\mathrm{g}}$, the span of local Bragg wavelengths is approximately \(\Delta\lambda_{\mathrm{chirp}}\approx(2n_{\mathrm{eff}}^2/n_{\mathrm{g}})|d\Lambda/dz|L_{\mathrm{g}}\), where \(n_{\mathrm{eff}}\) and $n_{\mathrm{g}}$ are the effective and group indices evaluated near the central Bragg wavelength. This approximation assumes approximately constant modal properties over the span. Modulation strength and apodization further shape the reflectivity and usable bandwidth \cite{Tan2008Chip-scaleGratings,Cheng2026Communication-readyMicroresonators}. The reflection-band position and bandwidth thus provide design controls for suppressing competing Raman oscillation without thickening the core to reduce cladding overlap. The band defines the region of strong resonant feedback, rather than a strict boundary on the emitted Kerr-comb spectrum, which can extend beyond the nominal reflector bandwidth \cite{Wildi2023DissipativeMicroresonators}.

\textbf{Bragg-mirror phase engineering for expanded cavity dispersion.} Figure~\ref{fig:concept}(c) contrasts the restricted dispersion range available through waveguide geometry engineering with the expanded range enabled by engineering CBG mirrors. For the fundamental transverse-electric (TE) mode of the thin-film geometry considered here, the waveguide group velocity dispersion (GVD), \(\beta_2=\partial^2\beta/\partial\omega^2\), is normal ($\beta_2>0$) near the pump wavelength.

The mirror phases enter the resonance condition \(2\beta(\omega)L+\phi_1(\omega)+\phi_2(\omega)=2\pi m\), where \(L\) is the intracavity waveguide length, $\beta$ is the waveguide propagation constant and \(m\) is an integer. The total round-trip group-delay dispersion (GDD) is consequently \(\mathrm{GDD}_{\mathrm{rt}}=2L\beta_2+\mathrm{GDD}_1+\mathrm{GDD}_2\), where \(\mathrm{GDD}_j=\partial^2\phi_j/\partial\omega^2\). A CBG reflects different wavelengths at different depths, producing a wavelength-dependent reflection delay controlled through the chirp rate and orientation \cite{Tan2008Chip-scaleGratings,Cheng2026Communication-readyMicroresonators}.

The mirror GDD can greatly exceed the waveguide contribution in magnitude. Negative mirror GDD can therefore overcome the normal waveguide contribution and provide large anomalous cavity dispersion, while positive mirror GDD can increase normal cavity dispersion. This extends both the sign and magnitude of accessible dispersion beyond conventional waveguide-geometry engineering (Fig.~\ref{fig:concept}(c)), allowing the intracavity waveguide dimensions to be selected independently for low loss and nonlinear interaction.

\begin{figure*}[t]
\centering\includegraphics[width=\textwidth]{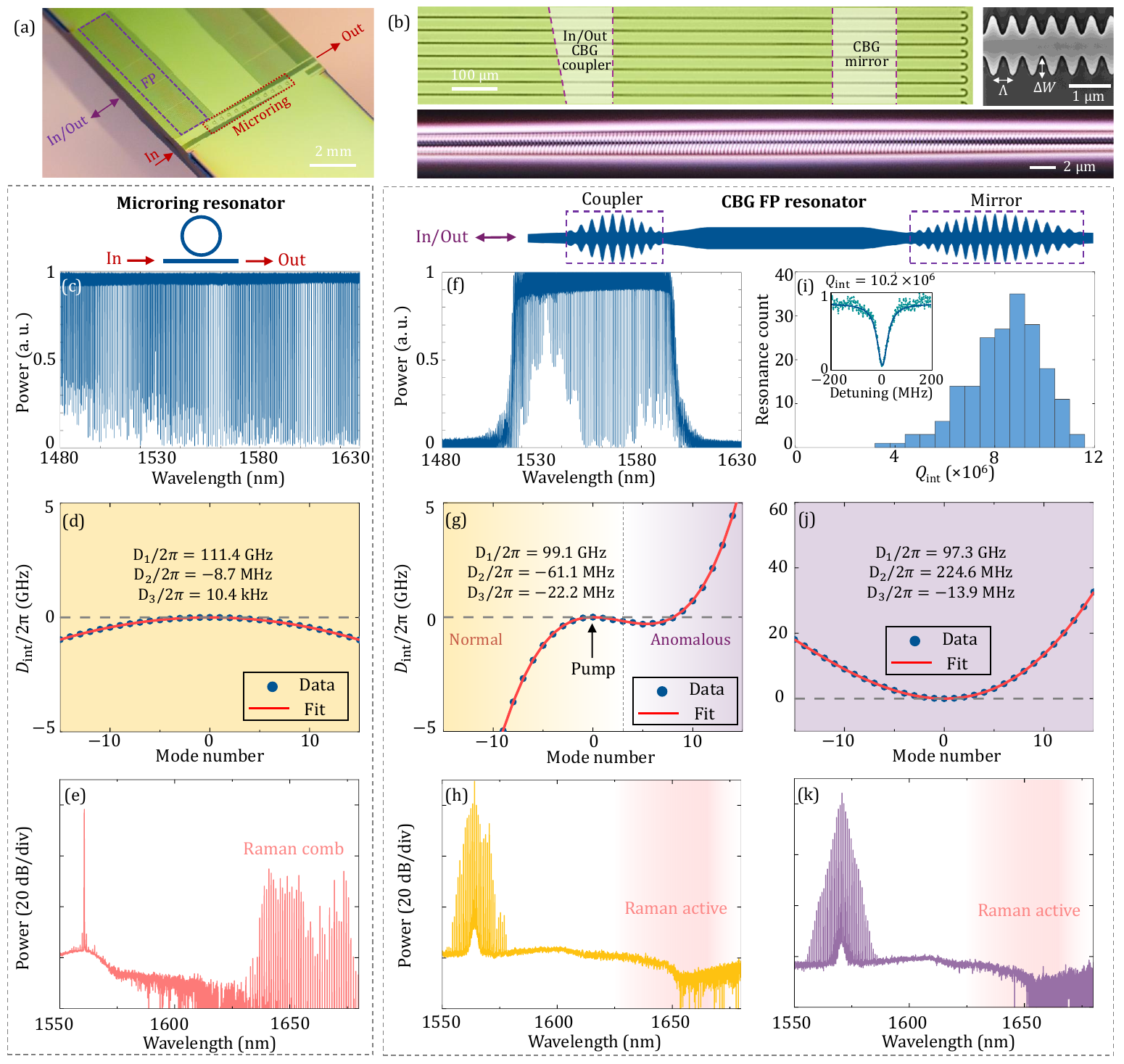}
\caption{Experimental characterization and validation of Raman suppression and cavity dispersion engineering. (a) Photograph of the fabricated chip showing the microrings and CBG--FP resonators. (b) Optical micrograph and scanning electron microscope images detailing the FP cavities and the CBG geometry. (c--e) Performance of the conventional reference microring: (c) broadband transmission spectrum, (d) measured integrated dispersion showing limited normal dispersion, and (e) optical spectrum exhibiting severe Raman oscillation that competes with the Kerr comb. (f--k) Characterization of the engineered CBG--FP resonators: (f) a representative reflection spectrum; (i) the intrinsic-$Q$ distribution, with a representative resonance fit in the inset; and measured integrated dispersion profiles exhibiting (g) normal dispersion at the pump and (j) strong anomalous dispersion. (h,k) Corresponding Kerr-comb spectra, showing no detectable Raman oscillation within the recorded spectral range. The shaded regions indicate the Raman-active spectral region.}
\label{fig:characterization}
\end{figure*}

\textbf{Cavity design for high-power, high-efficiency DKSs.}
In the approximate localized-soliton model \cite{Kondratiev2023AnalysisScheme,Cole2018}, the extracted
soliton-envelope power scales as
$P_{\mathrm{sol}}\propto\eta\kappa\sqrt{D\delta}$,
with the free spectral range (FSR), nonlinear parameters and pump wavelength held
fixed. Here, $D$ quantifies the effective cavity dispersion, including the mirror contributions; positive $D$ corresponds to anomalous dispersion and negative total round-trip GDD. $\delta$ is the effective pump--cavity detuning, $\kappa=\kappa_{\mathrm{i}}+\kappa_1+\kappa_2$ is the total decay rate, and $\eta=\kappa_1/\kappa$ is the loading factor for a collecting port. Pump power determines the accessible detuning range \cite{Coen2013, Kondratiev2023AnalysisScheme}, whose
approximate upper boundary scales as
$\delta_{\max}\propto\eta P_{\mathrm{in}}/\kappa$. Here, $P_{\mathrm{in}}$ is the on-chip input pump power. For operation near this boundary,
\[
P_{\mathrm{sol}}
\propto
\eta^{3/2}\sqrt{\kappa D P_{\mathrm{in}}},
\qquad
\mathrm{CE}_{\mathrm{sol}}
=\frac{P_{\mathrm{sol}}}{P_{\mathrm{in}}}
\propto
\eta^{3/2}\sqrt{\frac{\kappa D}{P_{\mathrm{in}}}}.
\]
These scalings motivate large anomalous dispersion and high loading factor.

Asymmetric FP mirrors favor extraction through the collecting port (the coupler-mirror port in
Fig.~\ref{fig:concept}(a)) by suppressing leakage at the opposite mirror ($\kappa_{\mathrm{2}}$). Together with low intrinsic loss $\kappa_{\mathrm{i}}$ (or high intrinsic $Q$) and strong collecting-port coupling ($\kappa_{\mathrm{1}}$), this allows a high loading factor.
The FP architecture also provides a route to
increasing $D$ through the mirror reflection phases,
extending the accessible dispersion range beyond
conventional waveguide-geometry engineering (Fig.~\ref{fig:concept}(c)).
This flexibility allows large anomalous cavity dispersion
while retaining waveguide dimensions selected for low
propagation loss, thereby supporting a high loading factor
under strong output coupling.

For a fixed device along this approximate operating boundary, increasing pump power raises comb output but reduces CE. The pumping conditions favoring maximum power therefore differ from those favoring maximum efficiency. These leading-order scalings provide qualitative design guidance; Section~\ref{sec:ce} evaluates the operating range using numerical simulations and experimental measurements.

\begin{figure*}[t]
\centering\includegraphics[width=\textwidth]{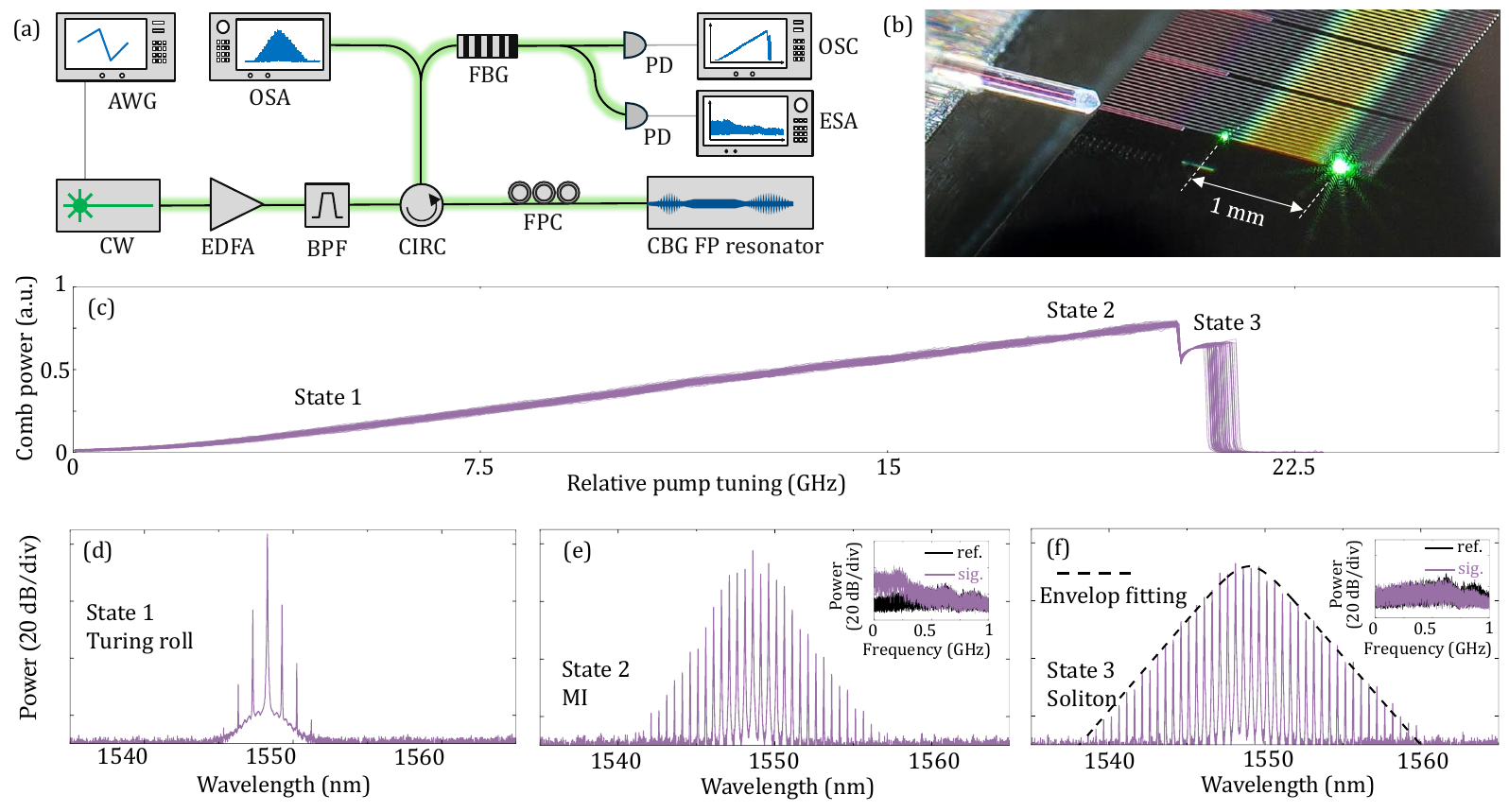}
\caption{
Deterministic access and formation dynamics of single DKSs.
(a) Experimental setup for soliton generation and
characterization. AWG, arbitrary waveform generator;
EDFA, erbium-doped fiber amplifier; BPF, bandpass filter;
CIRC, circulator; FPC, fiber polarization controller;
FBG, fiber Bragg grating; PD, photodetector;
OSA, optical spectrum analyzer; OSC, oscilloscope;
ESA, electrical spectrum analyzer.
(b) Photograph of the CBG--FP resonators. Scattered green
light from third-harmonic generation indicates the
grating positions.
(c) Filtered comb-power traces from 100 forward pump
sweeps at a fixed on-chip pump power of 239~mW, showing
a single-DKS step in every scan.
(d--f) Representative optical spectra of the Turing-roll,
modulation-instability (MI) and single-DKS states,
respectively. The insets compare the RF noise of the MI
and single-DKS states with the reference level.
The dashed curve in (f) is a $\operatorname{sech}^{2}$ fit
to the soliton spectral envelope.}

\label{fig:deterministic}
\end{figure*}

\begin{figure*}[t]
\centering\includegraphics[width=\textwidth]{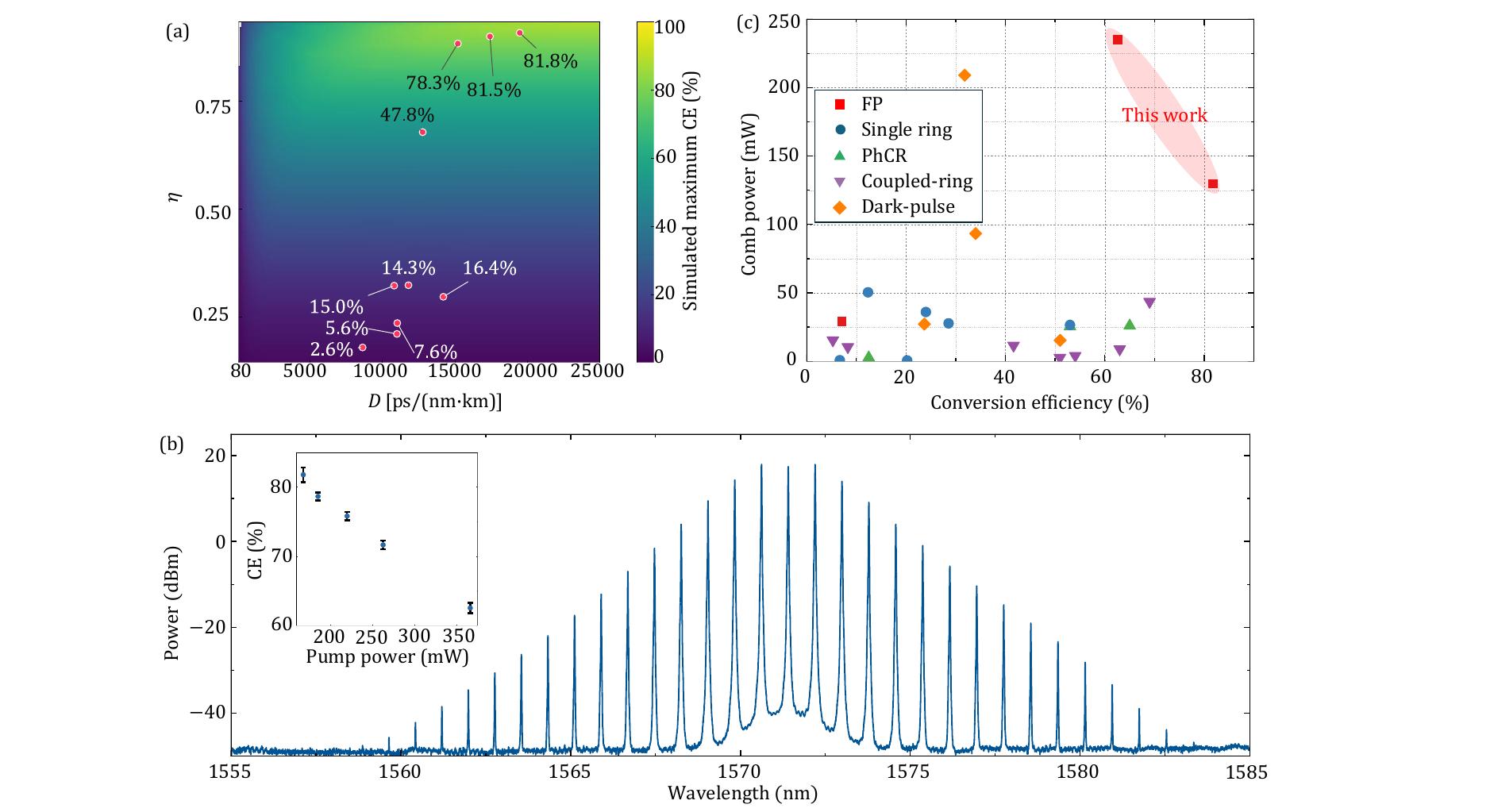}
\caption{Conversion efficiency and output power of dispersion-
and coupling-engineered single-DKS microcombs.
For this work, all CE and comb-power values exclude the pump-frequency
line and are referenced on chip.
(a) Simulated maximum CE versus cavity dispersion $D$
and collected-port loading factor $\eta$, with pump power
and detuning optimized for each parameter pair.
Red dots mark the maximum CEs measured at different
resonances, either within the same device or across
different fabricated devices.
(b) Representative single-DKS spectrum, yielding
192~mW of comb power at 71.6\% CE.
Inset: pump-power-dependent CE.
(c) Comparison with reported microcombs operating with
a single DKS or a single dark pulse. Red squares indicate
operating points of this work, including 130~mW at the
peak CE of 81.8\% and 235~mW at 62.5\% CE. The red shading provides a visual guide to the approximate operating range of this work.
Error bars represent combined standard uncertainties.
Calibration details and comparison data are provided
in Section~2 and Table~S1 of the Supplement. PhCR, photonic-crystal ring resonator.}

\label{fig:efficiency}
\end{figure*}

\section{Cavity-dispersion engineering and Raman suppression}\label{sec:characterization}

The resonators are fabricated in a 340-nm-thick SiN platform with
silica cladding, using an
electron-beam lithography procedure adapted from Ref.~\cite{Kim2023DesignPhotonics}
followed by a dry-etching process optimized for SiN.
Figure~\ref{fig:characterization}(a) shows the chip containing reference microring and
asymmetric CBG--FP microresonators, while Fig.~\ref{fig:characterization}(b) shows the FP
cavities and grating geometry. Each FP cavity consists of a
315-\textmu m-long, 3-\textmu m-wide uniform waveguide connected to the
gratings through 200-\textmu m-long adiabatic tapers. The waveguide
width balances low sidewall-scattering loss against a moderate
effective mode area for Kerr interaction. Mirror-phase engineering
allows this geometry to be selected without requiring anomalous
waveguide dispersion. The resulting cavities have FSRs near
100~GHz.

The gratings use sinusoidal sidewall modulation with Blackman
apodization to suppress reflection sidelobes and group-delay
ripple. The local grating period $\Lambda$ and peak-to-peak
waveguide-width modulation $\Delta W$ are indicated in Fig.~\ref{fig:characterization}(b).
The average grating-waveguide width is 1~\textmu m, and the
high-reflectivity end mirror is 150~\textmu m long. Varying the
input--output grating length across groups of devices with
different chirp rates provides joint control of reflectivity,
external coupling, and cavity dispersion. The grating design
and simulated responses are detailed in Section~1 of the Supplement.

We first compare the spectral feedback of the two cavity
architectures in the fundamental TE mode. The reference microring, fabricated with the same
3-\textmu m-wide waveguide, supports resonances throughout the
measured range (Fig.~\ref{fig:characterization}(c)). By contrast, the representative
CBG--FP reflection spectrum concentrates well-resolved resonances
within a band spanning approximately 1520--1600~nm (Fig.~\ref{fig:characterization}(f)).
For pumping near 1571~nm, the silica Raman gain maximum lies
near 1686~nm, about 86~nm beyond the long-wavelength band edge,
outside this principal reflection band. This response implements the
spectral-feedback selection described
in Section~\ref{sec:principle}. The measured intrinsic-$Q$ distribution peaks near $9\times10^6$
(Fig.~\ref{fig:characterization}(i)), with a representative resonance fit yielding
$Q_{\mathrm{int}}=10.2\times10^6$. These measurements establish intrinsic
$Q$ on the order of $10^7$ in the grating-defined
cavities, supporting efficient extraction under strong output
coupling.

We characterize cavity dispersion using
$D_{\mathrm{int}}(\mu)=\omega_\mu-\omega_0-D_1\mu
=D_2\mu^2/2+D_3\mu^3/6+\cdots$,
where $\mu$ is the mode index relative to the reference resonance
at $\omega_0$ and $D_1/(2\pi)$ is the local FSR. The
$D_2$ coefficient is extracted by fitting the measured resonance
frequencies (Figs.~\ref{fig:characterization}(d), \ref{fig:characterization}(g), and \ref{fig:characterization}(j)), with positive $D_2$ corresponding
to anomalous dispersion. For the power--efficiency analysis,
we use the equivalent dispersion parameter
$D=n_{\mathrm{g}}D_2/(2\pi\lambda^2f_{\mathrm{FSR}}^2)$,
where $f_{\mathrm{FSR}}=D_1/(2\pi)$ and $n_{\mathrm{g}}$ is the group index.

The reference microring exhibits normal dispersion, with
$D_2/(2\pi)=-8.67$~MHz (Fig.~\ref{fig:characterization}(d)). Two separate FP designs
demonstrate the expanded dispersion range. One has normal
dispersion at the pump, with $D_2/(2\pi)=-61.1$~MHz and a
pronounced third-order contribution (Fig.~\ref{fig:characterization}(g)); the colored
regions indicate normal and anomalous local dispersion across
the profile. The other has strong anomalous dispersion, with
$D_2/(2\pi)=224.6$~MHz (Fig.~\ref{fig:characterization}(j)), despite the normal waveguide
contribution. Differentiating the round-trip resonance condition introduced in Section~\ref{sec:principle} relates the measured modal dispersion to the round-trip GDD through $\mathrm{GDD}_{\mathrm{rt}}=-2\pi D_2/D_1^3$. The
anomalous-dispersion cavity has a round-trip GDD of approximately
$-3.9\times10^4$~fs$^2$. The estimated mirror contribution is
approximately $-4.0\times10^4$~fs$^2$, roughly 40 times larger
in magnitude than, and opposite in sign to, the waveguide
contribution of approximately $+1.0\times10^3$~fs$^2$ estimated
from the reference microring. Mirror reflection therefore
dominates the cavity dispersion rather than merely compensating
the normal waveguide contribution.

We next examine Kerr-comb generation and competing Raman
emission. In the reference microring, stimulated Raman
oscillation begins at an on-chip pump power of 1.8~mW, before
Kerr-comb formation. Figure~\ref{fig:characterization}(e) shows the Raman-shifted comb at
31.6~mW. The engineered FP cavities support Kerr-comb generation under
normal and anomalous dispersion at the pump
(Figs.~\ref{fig:characterization}(h) and \ref{fig:characterization}(k)), at on-chip pump powers of 309 and 376~mW,
respectively. No competing Raman oscillation is detected within
the recorded spectral range, consistent
with reduced Stokes feedback from the finite reflection band.
Together, these measurements demonstrate large cavity-dispersion
control and Kerr-comb generation with suppressed Raman
oscillation in thin-film SiN. We next examine the initiation of single-DKS states.

\section{Deterministic and direct single-DKS generation}
\label{deterministic}

We investigate single-DKS initiation by forward tuning the pump
frequency across a resonance of an engineered CBG--FP cavity.
Figure~\ref{fig:deterministic}(a) shows the experimental setup. An amplified CW pump
is filtered and coupled to the fundamental TE mode of the resonator.
A circulator separates the reflected output, which is sent to an
optical spectrum analyzer and, after pump rejection by a fiber
Bragg grating (FBG), to a photodetector for comb-power traces and radio-frequency (RF) noise measurements. The pump frequency is swept by an arbitrary
waveform generator driving the laser piezoelectric actuator.
The green light visible at the grating positions in Fig.~\ref{fig:deterministic}(b)
originates from third-harmonic generation under resonant pumping.

At a fixed on-chip pump power of 239~mW, we repeat the forward
sweep 100 times, resetting the laser to the same initial conditions
before each scan. All 100 traces in Fig.~\ref{fig:deterministic}(c) exhibit a reproducible
step in filtered comb power, with no intermediate multisoliton
steps observed. The optical spectra in Fig.~\ref{fig:deterministic}(d--f) identify the states encountered
during the sweep. As the pump is tuned from the blue-detuned side
of the resonance toward the red-detuned side, the comb evolves
from a Turing-roll state (Fig.~\ref{fig:deterministic}(d)) through a
modulation-instability (MI) state (Fig.~\ref{fig:deterministic}(e)) to a single-DKS
state (Fig.~\ref{fig:deterministic}(f)). The latter is identified from the combined
evidence of single-FSR line spacing, a smooth, characteristic
$\operatorname{sech}^{2}$ spectral envelope, and low RF noise. Entry into this state is
accompanied by a drop in filtered comb power and a reduction in
low-frequency RF noise to the reference level. The single-soliton
step appears in every repeated scan, demonstrating deterministic
access under these initiation conditions. The single-DKS state can also be reached by manually tuning the
pump frequency forward, without fast sweeps \cite{Stone2018} or backward tuning \cite{Guo2017UniversalMicroresonators, zheng2026engineered}.
Together with the absence of an intermediate multisoliton
step, these observations demonstrate direct, thermally
accessible single-DKS generation.
The observed thermal accessibility is
consistent with the intracavity soliton power limiting the power
reduction during formation and the associated thermal resonance
shift \cite{Jacobsen2025High-powerGeneration}.

Reproducible access is observed within a finite pump-power
window. For this device, every tested scan reaches the
single-soliton step at on-chip pump powers of approximately
197--265~mW. Between 139 and 197~mW, single solitons are
generated in some scans, while the remaining scans return
directly to the CW state. Within the tested pump-power range below 139~mW or above 265~mW,
no soliton steps are observed. The operating window is device specific and can vary with
cavity dispersion, coupling, and initiation conditions.
These measurements establish reproducible single-DKS
generation by simple forward tuning within a defined
pump-power window. We next examine the output power and
CE obtained through dispersion and coupling design.

\section{High-efficiency, high-power soliton microcombs}\label{sec:ce}

We evaluate the on-chip comb output power $P_{\mathrm{comb}}$,
summed over all comb lines except the pump-frequency line, and
the corresponding pump-to-comb CE.
This pump-excluded definition is used consistently for the
numerical and experimental results below, whereas
$P_{\mathrm{sol}}$ in Section~\ref{sec:principle} describes the localized
soliton-envelope power used for qualitative scaling.
Figure~\ref{fig:efficiency}(a) maps the maximum CE obtained by numerically solving
the Fabry--P\'erot Lugiato--Lefever equation (FP-LLE) \cite{Cole2018}, with pump power and detuning optimized for each
dispersion--loading-factor pair. The model and optimization procedure are detailed in
Section~4 of the Supplement.
Building on the design considerations in Section~\ref{sec:principle}, the
simulated map identifies the combination of large anomalous
cavity dispersion and large loading factor as a route to
high CE. Within the simulated parameter range, CEs above
80\% occur for loading factors $\eta\gtrsim0.9$ and dispersion
parameters $D$ of order
$10^{4}~\mathrm{ps}/(\mathrm{nm}\cdot\mathrm{km})$.

To explore this design space experimentally, we measure
different resonances in CBG--FP devices fabricated with
different grating chirp rates and input--output grating
lengths. These measurements sample a range of cavity
dispersions and loading factors. The maximum CE measured
at each resonance is overlaid as a red dot in Fig.~\ref{fig:efficiency}(a),
with higher efficiencies occurring toward the high-loading-factor, large-anomalous-dispersion region, consistent
with the simulated trend.

The highest CE is obtained with the anomalous-dispersion
device characterized in Fig.~\ref{fig:characterization}(j), pumped near 1571.5~nm.
At the pump wavelength,
$D\approx1.93\times10^{4}~\mathrm{ps}/(\mathrm{nm}\cdot\mathrm{km})$
and $\eta\approx0.91$, placing the device in the high-CE
region of Fig.~\ref{fig:efficiency}(a). The high-CE devices also
support single-DKS generation using the forward-tuning procedure
described in Section~\ref{deterministic}. The representative single-DKS
spectrum in Fig.~\ref{fig:efficiency}(b) has an on-chip comb output of 192~mW
at a CE of 71.6\%, obtained with 268~mW of on-chip pump
power. The strongest non-pump comb line reaches 59.9~mW.
The on-chip power calibration is detailed in Section~2 of the Supplement.

The peak CE is $81.8\%$, corresponding to 130~mW
of comb output excluding the pump-frequency line at
approximately 159~mW of on-chip pump power.
Including the measured pump-frequency output gives a
total comb-output efficiency approaching 90\%. Varying the pump power reveals a trade-off between CE
and comb power (inset of Fig.~\ref{fig:efficiency}(b)).
At a higher pump power of 376~mW, the pump-excluded comb
output increases to 235~mW at a CE of 62.5\%.
As described in Section~\ref{sec:principle}, the maximum efficiency and maximum measured comb
power occur at different pumping conditions; increasing
pump power does not produce a proportional increase in
comb output. The CE error bars represent combined standard
uncertainties, as described in Section~2 of the Supplement.

Figure~\ref{fig:efficiency}(c) compares these operating points with reported
microcombs operating with a single DKS or a single dark
pulse. The comparison data, spectral spans and references
are listed in Section~6 of the Supplement.
The measured pump-excluded CE of 82\% is the highest among
the CW-driven single-DKS microcombs included in this
comparison. The simultaneous output of 130~mW at this
efficiency, together with the separate 235~mW operating
point at 62.5\% CE, demonstrates the combination of high
CE and substantial available comb power.
These results are obtained by engineering dispersion and
output coupling within a single CBG--FP resonator, without
an auxiliary resonator \cite{Helgason2023SurpassingMicrocombs} or selective
clockwise--counterclockwise mode coupling \cite{Zang2025LaserResonator}.

The choice of FSR changes the dispersion and coupling
required to maintain CE and comb power.
At fixed on-chip pump power, the model indicates that a
smaller FSR requires larger anomalous dispersion $D$ at
fixed loading factor $\eta$, or higher $\eta$ at fixed $D$.
Conversely, a larger FSR can relax these requirements,
allowing high CE to be maintained with smaller $D$.
Reducing $D$ can broaden the soliton spectrum, providing
a design trade-off between line spacing and spectral
coverage. The investigated design paths and their bandwidth
dependence are detailed in Section~5 of the
Supplement.

The high-CE regime concentrates output power within a
relatively narrow spectral bandwidth. Higher-order cavity
dispersion provides an additional means of extending the
spectrum through dispersive-wave emission \cite{Brasch2016PhotonicRadiation}, as illustrated
by the additional devices in Section~3 of the
Supplement. These results highlight the scope for
engineering spectral coverage alongside conversion
efficiency and total output power.

\FloatBarrier
\section{Conclusion}

We demonstrate direct, deterministic access to high-power,
high-efficiency single DKSs in thin-film SiN using CBG--FP
resonators. Mirror-amplitude engineering reduces resonant
feedback near the silica Raman gain maximum, suppressing
competing Raman oscillation, while mirror-phase engineering
provides large anomalous cavity dispersion beyond that
accessible through waveguide geometry alone. This additional
design freedom retains waveguide dimensions selected for
low propagation loss, supporting high intrinsic $Q$ and
efficient extraction through asymmetric mirror coupling.

The source delivers 130~mW of pump-excluded comb power
at 82\% conversion efficiency and reaches 235~mW at
62.5\% efficiency under higher pump power.
These operating points demonstrate simultaneous high
comb power and high conversion efficiency, with different
pumping conditions favoring efficiency or output power. By combining spectral-feedback,
dispersion and output-coupling engineering within a low-loss
thin-film SiN platform, the CBG--FP architecture provides a
route toward soliton sources that share a photonic layer
with passive routing and processing circuits. Integration
with heterogeneous pump lasers \cite{Xiang2021LaserSilicon} could further enable compact
systems that generate, process and distribute multiple
optical carriers.

\section*{Funding}
European Union Horizon Europe Marie Sk\l{}odowska-Curie Actions (101119968); European Research Council (853522, 101213805); Danmarks Frie Forskningsfond (3164-00307B); Innovation Fund Denmark (2079-00040B, 4354-00020B).

\section*{Disclosures}
The authors declare no conflicts of interest.

\section*{Data availability}
Data underlying the results presented in this paper are not publicly available at this time but may be obtained from the authors upon reasonable request.

\FloatBarrier
\bibliography{article-references}
\end{document}


\raggedbottom
\title{Supplementary Information:\\Unlocking thin-film silicon nitride for high-power, high-efficiency soliton microcombs}
\makeatletter
\let\sharedauthors@doauthor\doauthor
\def\doauthor#1#2#3{%
  \def\sharedauthors@name{#1}%
  \def\sharedauthors@equalname{Yi Zheng}%
  \ifx\sharedauthors@name\sharedauthors@equalname
    \sharedauthors@doauthor{#1}{#2}{%
      #3\comma@space
      \frontmatter@footnotemark{1}
    }%
  \else
    \sharedauthors@doauthor{#1}{#2}{#3}%
  \fi
}
\makeatother

\author{Haoyang Tan}
\altaffiliation{These authors contributed equally.}
\affiliation{DTU Electro, Department of Electrical and Photonics Engineering, Technical University of Denmark, DK-2800 Kgs. Lyngby, Denmark}
\author{Yi Zheng}
\email{yizhen@dtu.dk}
\affiliation{DTU Electro, Department of Electrical and Photonics Engineering, Technical University of Denmark, DK-2800 Kgs. Lyngby, Denmark}
\affiliation{AURORIC ApS, DK-4000 Roskilde, Denmark}
\author{Yang Liu}
\affiliation{DTU Electro, Department of Electrical and Photonics Engineering, Technical University of Denmark, DK-2800 Kgs. Lyngby, Denmark}
\author{Kresten Yvind}
\affiliation{DTU Electro, Department of Electrical and Photonics Engineering, Technical University of Denmark, DK-2800 Kgs. Lyngby, Denmark}
\affiliation{AURORIC ApS, DK-4000 Roskilde, Denmark}
\author{Minhao Pu}
\email{mipu@dtu.dk}
\affiliation{DTU Electro, Department of Electrical and Photonics Engineering, Technical University of Denmark, DK-2800 Kgs. Lyngby, Denmark}
\affiliation{AURORIC ApS, DK-4000 Roskilde, Denmark}

\begin{abstract}
This Supplement describes the grating design, conversion-efficiency calibration, uncertainty analysis, dispersive-wave measurements, Fabry--P\'erot (FP) mean-field model, scaling calculations, and comparisons with reported soliton microcombs.
\end{abstract}
\maketitle
\section{Grating design and cavity characterization}
\label{sec:design}

We calculate the complex reflection coefficient
$r(\omega)=\sqrt{R(\omega)}e^{i\phi(\omega)}$ of the
fundamental transverse-electric (TE) mode using
finite-difference time-domain (FDTD) simulations.
Here, $R(\omega)=|r(\omega)|^2$ is the power reflectivity,
and $\phi(\omega)$ is the reflection phase referenced to
the grating entrance. The reflection group-delay dispersion (GDD) is obtained from the second derivative of the unwrapped
reflection phase with respect to angular frequency,
$\mathrm{GDD}=\partial^2\phi/\partial\omega^2$.

The chirped Bragg gratings (CBGs) have a mean width of 1~\textmu m, a central period of 500~nm and a maximum per-sidewall modulation amplitude $A_{\max}=325$~nm. We use a Blackman apodization for the modulation amplitude and vary the magnitude of the period-chirp rate from 0.1 to 0.4~nm/\textmu m.

The grating sidewalls are modulated symmetrically about the
waveguide axis, giving a local waveguide width
\begin{equation}
W(z)=W_0+\frac{\Delta W}{2}A(z)\sin\vartheta(z),
\end{equation}
where $z$ is measured from the grating center,
$-L_g/2\leq z\leq L_g/2$, and $L_g$ is the grating length.
Here $W_0=1$~\textmu m is the mean waveguide width,
$\Delta W$ is the maximum peak-to-peak modulation of the full
waveguide width, and $A(z)$ is a dimensionless apodization
function with a maximum value of unity. $A_{\max}$ denotes
the maximum per-sidewall displacement amplitude. For symmetric
sidewall modulation, the displacement amplitude of each sidewall is
$A_{\max}=\Delta W/4$. Thus, the per-sidewall amplitude
$A_{\max}=325~\mathrm{nm}$ corresponds to
$\Delta W=1.30$~\textmu m.

For a linear period chirp,
$\Lambda(z)=\Lambda_0+Cz$, where $\Lambda_0=500~\mathrm{nm}$
is the central period and $C=d\Lambda/dz$ is the signed
chirp rate. The modulation phase satisfies
$d\vartheta/dz=2\pi/\Lambda(z)$. Expanding to first order
in $Cz/\Lambda_0$ gives
\begin{equation}
\vartheta(z)\approx
\frac{2\pi z}{\Lambda_0}
-\frac{\pi C}{\Lambda_0^2}z^2,
\end{equation}
where the phase origin is chosen such that $\vartheta(0)=0$. The chirp orientation relative to the cavity-facing grating entrance determines the sign of the
wavelength-dependent reflection delay and therefore the sign of the
mirror-GDD contribution discussed below.

The modulation amplitude follows a Blackman apodization,
\begin{equation}
A(z)=0.42
+0.5\cos\left(\frac{2\pi z}{L_g}\right)
+0.08\cos\left(\frac{4\pi z}{L_g}\right).
\end{equation}
This profile smoothly reduces the modulation amplitude to
zero at the grating ends, suppressing reflection sidelobes
and the associated group-delay ripple.

The chirp orientation controls the sign of the reflection
dispersion. When the local period increases from the
cavity-facing entrance toward the outer end, longer
wavelengths are reflected farther into the grating and
experience a larger reflection delay, providing a negative
reflection-GDD contribution. Reversing the chirp orientation
reverses this contribution.

\begin{figure*}[t]
\centering\includegraphics[width=\linewidth]{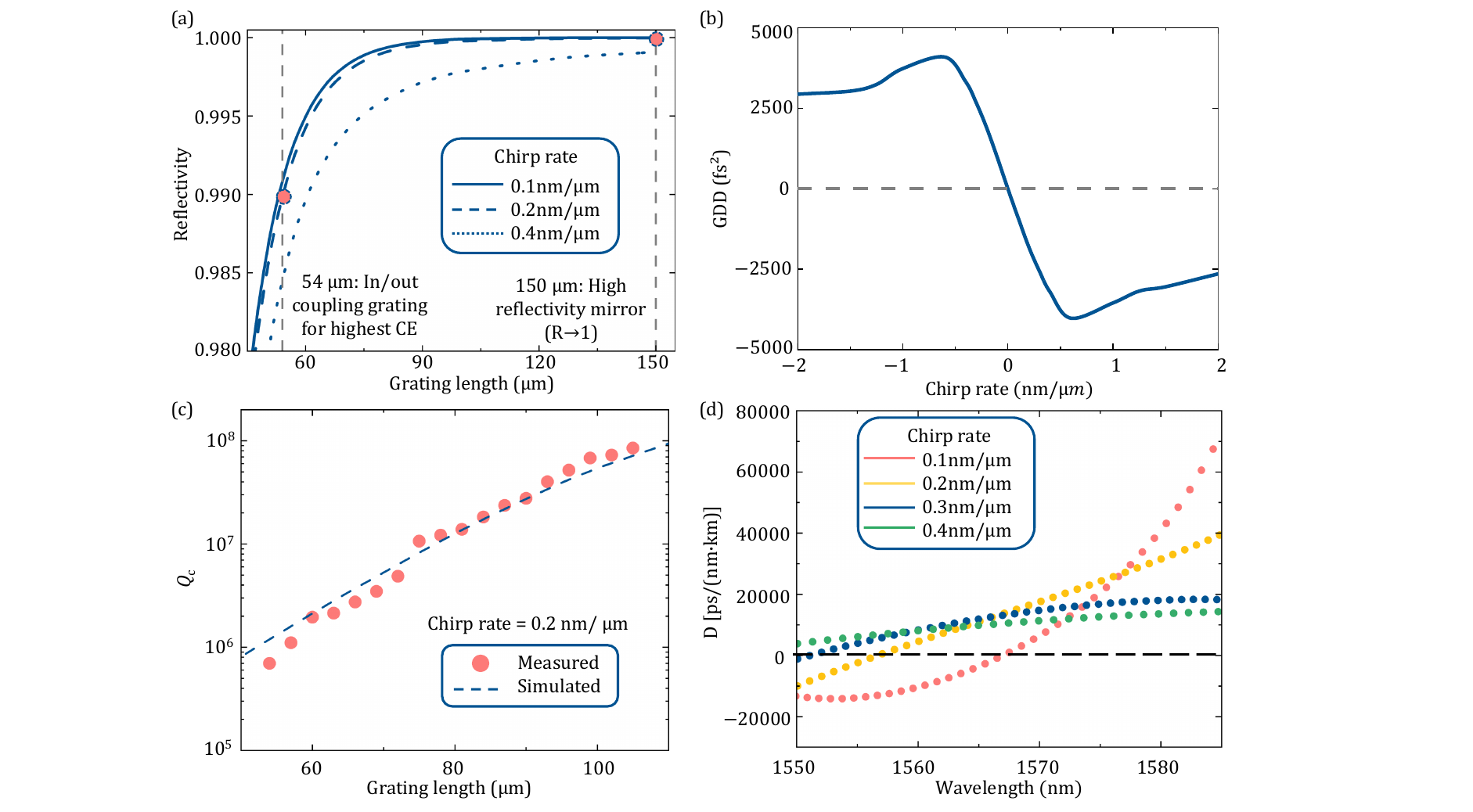}
\caption{Design, simulation, and experimental characterization of the CBG components. (a) Simulated reflectivity as a function of grating length for various chirp rates. The 150-\textmu m-long grating approaches unit reflectivity and serves as the end mirror; shorter input--output gratings provide the desired coupling conditions, including a 54-\textmu m grating for the highest-CE device. (b) Simulated reflection GDD versus period-chirp rate at the reflection-band center. (c) Measured coupling quality factor versus grating length for a chirp rate of 0.2~nm/\textmu m (red dots), compared with simulation (blue dashed line). (d) Measured wavelength-dependent cavity dispersion parameter $D$ for different chirp rates.}
\label{fig:S1}
\end{figure*}

For the 0.2-nm/\textmu m chirp rate, the simulated reflectivity is approximately 99.0 \% at a grating length of 54~\textmu m and approaches unity at 150~\textmu m [Fig.~\ref{fig:S1}(a)]. For an input--output mirror with reflectivity $R_1$, the coupling rate $\kappa_1$ and coupling quality factor $Q_{\mathrm{c}}$ are, in this lumped, lossless-mirror approximation,
\begin{equation}
 \kappa_1=-f_{\mathrm{FSR}}\ln R_1,\qquad Q_{\mathrm{c}}=\frac{\omega_0}{\kappa_1}.
\label{eq:coupling}
\end{equation}
Here $f_{\mathrm{FSR}}$ is the free spectral range (FSR) and $\omega_0$ is the resonance angular frequency. The simulated curve gives $Q_{\mathrm{c}}\approx1.2\times10^6$ at a grating length of 54~\textmu m and a nominal $Q_{\mathrm{c}}$ of approximately $6\times10^8$ at 150~\textmu m; the latter estimate is sensitive to numerical precision as $R\rightarrow1$. The measured 54-\textmu m device has $Q_{\mathrm{c}}\approx0.70\times10^6$, and the measured length dependence follows the simulated trend [Fig.~\ref{fig:S1}(c)].

\begin{figure*}[t]\centering
\includegraphics[width=\textwidth]{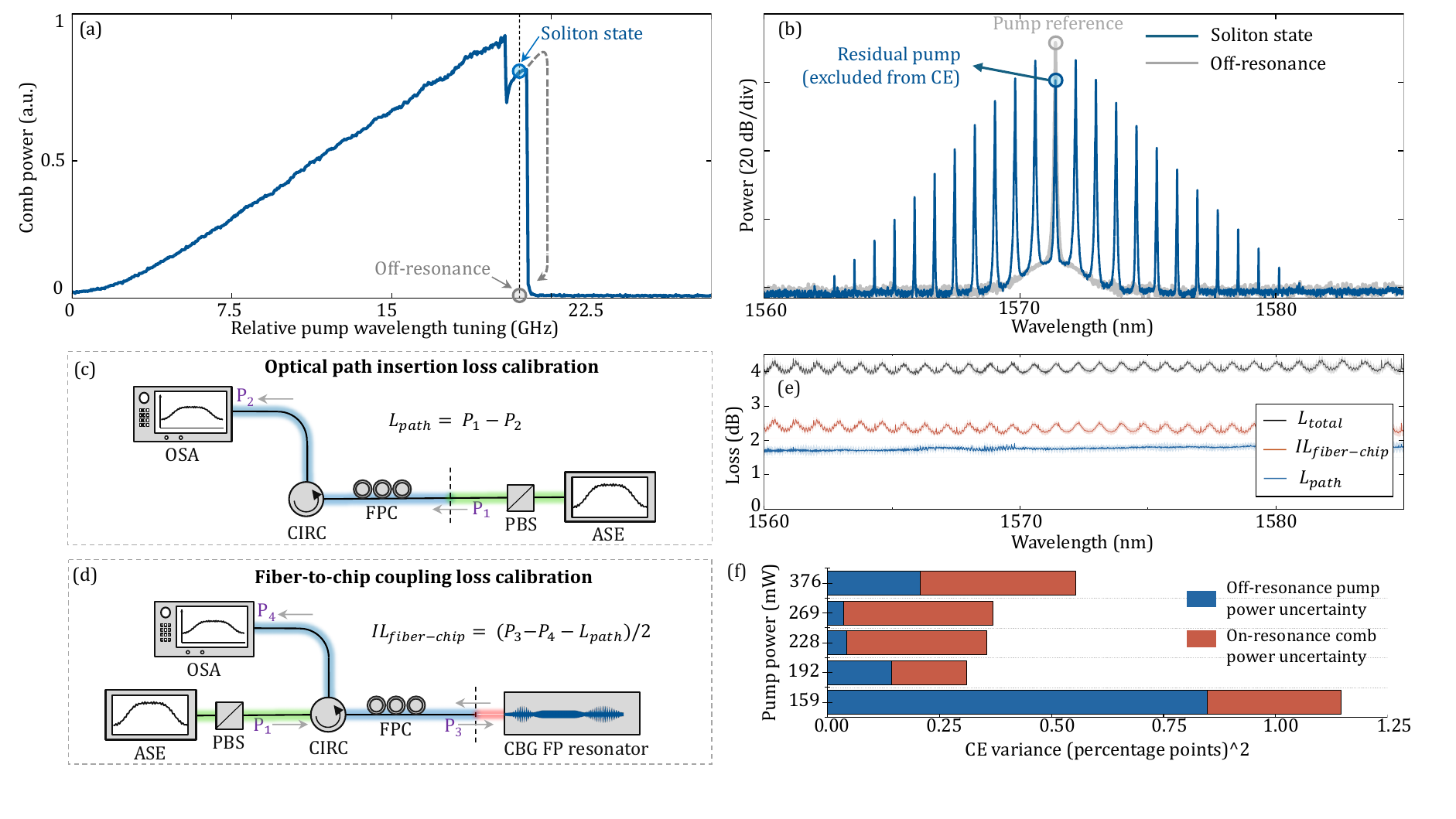}
\caption{Conversion-efficiency measurement, loss calibration, and uncertainty analysis. (a) Pump-tuning trace showing the soliton and off-resonance states used to acquire the spectra at the same pump wavelength. (b) Soliton-state spectrum (blue) and off-resonance pump reference (gray). (c) Optical-path calibration defining $P_1$, $P_2$, and $L_{\mathrm{path}}$. (d) Fiber--chip coupling calibration defining $P_3$, $P_4$, and the loss per facet $\mathrm{IL}_{\text{fiber-chip}}$. (e) Mean total output loss $L_{\mathrm{total}}$ (black), fiber--chip coupling loss $\mathrm{IL}_{\text{fiber-chip}}$ (orange), and optical-path loss $L_{\mathrm{path}}$ (blue) from five measurements. Shaded regions indicate one standard deviation. (f) CE variance at five pump powers. The blue and orange segments give the CE variance contributions from the off-resonance pump and on-resonance comb power uncertainties, respectively, in squared percentage points. The square root of their sum gives the combined standard uncertainty ($k=1$).}
\label{fig:S2}
\end{figure*}

Figure~\ref{fig:S1}(b) shows the simulated reflection GDD at the reflection-band center as a function of period-chirp rate.

We calculate the effective cavity dispersion parameter $D$ in Fig.~\ref{fig:S1}(d) from the second-order dispersion coefficient $D_2$, which we extract from a local fit to the measured integrated dispersion:
\begin{equation}
 D=\frac{n_g}{\lambda^2 f_{\mathrm{FSR}}^2}\frac{D_2}{2\pi}.
\label{eq:GVD}
\end{equation}

Here, $n_g$ is the group index. The parameter $D$ describes
the full cavity dispersion, including the mirror contributions,
rather than the waveguide group-velocity dispersion (GVD) $\beta_2$ alone. Positive $D$
corresponds to anomalous cavity dispersion. Let $\Phi(\omega)$ denote the full round-trip
phase. Differentiating the resonance condition
$\Phi(\omega_\mu)=2\pi m$ gives
$D_1=2\pi/(\partial\Phi/\partial\omega)$ and
$\mathrm{GDD}_{\mathrm{rt}}
=\partial^2\Phi/\partial\omega^2
=-2\pi D_2/D_1^3$, with all quantities evaluated at the
reference resonance. Positive $D$ and $D_2$ therefore
correspond to anomalous cavity dispersion and negative
round-trip GDD.
For the device with the highest measured conversion efficiency (CE), the 78.3 \%, 81.5 \% and 81.8 \% CE values plotted in Fig.~4(a) of the main article correspond to pump wavelengths of 1568.2, 1569.9 and 1571.5~nm, respectively, with corresponding values of  $D$ of approximately $1.52\times10^4$, $1.74\times10^4$ and $1.93\times10^4$~ps/(nm$\cdot$km).

Grating length and chirp rate affect both reflectivity and dispersion and should be optimized jointly. Smaller chirp rates produce stronger wavelength dependence, allowing larger anomalous dispersion at longer wavelengths within the measured range. Shortening the coupling grating increases coupling strength, but also lowers the loaded $Q$ and raises the required pump power.

\begin{figure*}[t]\centering\includegraphics[width=\textwidth]{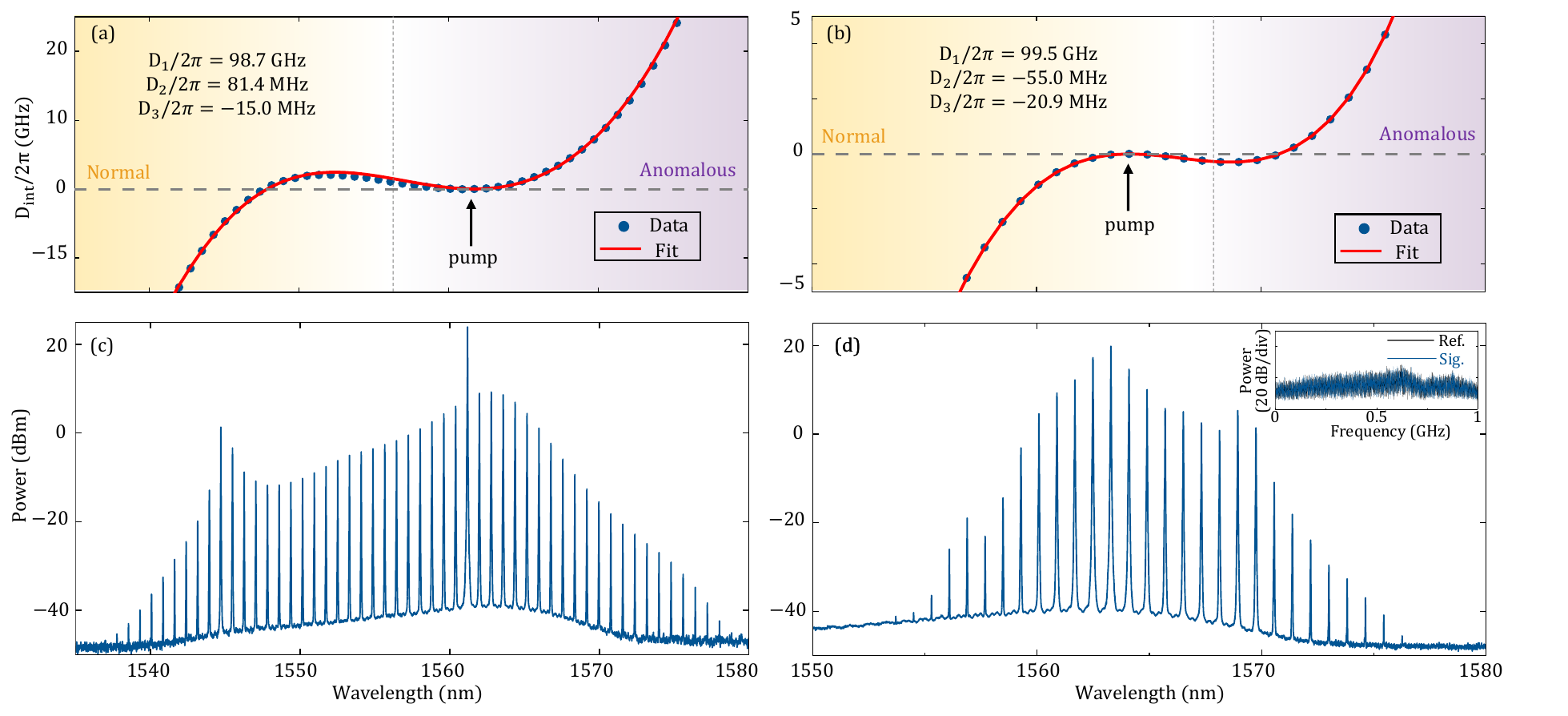}
\caption{Dispersive-wave generation with higher-order cavity dispersion. (a,b) Measured (dots) and fitted (curves) integrated-dispersion profiles. Higher-order dispersion supports phase matching for dispersive-wave (DW) emission. (c,d) Corresponding comb spectra of the DKS state (c) and dark-pulse state (d) with DW emission, extending the comb bandwidths. Inset in (d): radio-frequency noise of a dark-pulse state (blue), compared with the reference trace (gray).}
\label{fig:S3}
\end{figure*}

\section{Conversion efficiency, loss calibration, and uncertainty}
\label{sec:calibration}
\subsection{Off-resonance reference and loss correction}
The on-chip pump-to-comb conversion efficiency is $\epsilon=P_{\mathrm{comb,out}}/P_{\mathrm{in}}$, excluding the pumped mode. Unless stated otherwise, all conversion efficiencies reported in Section~5 of the main article refer to this pump-excluded, on-chip-referenced definition. We use the off-resonance reflected pump as a power reference to normalize the measured on-resonance comb power ~\cite{Helgason2023SurpassingMicrocombs}. We first record a soliton spectrum (blue) at a selected pump wavelength, typically near the largest accessible soliton detuning. We then tune the laser completely out of resonance and return to the original wavelength to record the off-resonance pump reference (gray) [Figs.~\ref{fig:S2}(a,b)]. Pump power, polarization and collection optics are maintained in both measurements. Both spectra are collected from the same input--output port.

The direct comb-to-reference power ratio assumes the same output attenuation at the comb and pump wavelengths. We correct for the wavelength dependence using the broadband measurements in Fig.~\ref{fig:S2}(c,d). In panel (c), $P_1$ is the input reference power for the optical path and $P_2$ is the power measured by the optical spectrum analyzer (OSA). In panel (d), $P_3$ is the incident power at the input-fiber reference plane and $P_4$ is the reflected power measured by the OSA. All four readings are wavelength dependent and are expressed in dBm. Assuming unit end-mirror reflectivity and equal coupling loss from chip to fiber and fiber to chip, the losses in dB are
\begin{equation}
\begin{aligned}
 L_{\mathrm{path}}(\lambda)&=P_1(\lambda)-P_2(\lambda),\\
 \mathrm{IL}_{\text{fiber-chip}}(\lambda)&\simeq\frac{P_3(\lambda)-P_4(\lambda)-L_{\mathrm{path}}(\lambda)}{2},\\
 L_{\mathrm{total}}(\lambda)&=\mathrm{IL}_{\text{fiber-chip}}(\lambda)+L_{\mathrm{path}}(\lambda).
\end{aligned}
\label{eq:IL}
\end{equation}
Here $L_{\mathrm{path}}$ is the loss from the fiber reference plane to the OSA input, measured in Fig.~\ref{fig:S2}(c). The fiber-chip coupling loss per facet is $\mathrm{IL}_{\text{fiber-chip}}$, and $L_{\mathrm{total}}$ is the total loss from the on-chip output to the OSA input. Five measurements under identical conditions give the mean loss curves and their repeatability in Fig.~\ref{fig:S2}(e). For the example near a pump wavelength of 1571.5~nm, the mean facet insertion loss is approximately 2.48~dB.

Let $p_\mu$ be the measured power in comb line $\mu$, with $\mu=0$ denoting the pumped mode, and let $p_{\mathrm{off}}$ be the off-resonance reference power at the pump wavelength. We express both powers in watts. The calibrated CE is
\begin{equation}
 \epsilon=\frac{\displaystyle\sum_{\mu\ne0}p_\mu
 10^{[\overline L_{\mathrm{total}}(\lambda_\mu)-\overline L_{\mathrm{total}}(\lambda_p)]/10}}
 {p_{\mathrm{off}}}.
\label{eq:CEcorrect}
\end{equation}
The sum includes all resolved non-pump comb lines. Here $\lambda_\mu$ and $\lambda_p$ are the wavelength of comb line $\mu$ and the pump, respectively, and the overbar denotes the mean over the loss measurements. The multiplicative factor in \eqref{eq:CEcorrect} applies a line-by-line correction that references each comb line's output loss to the pump-wavelength loss. Absolute powers in the main article use $P_{\mathrm{in}}=P_{\mathrm{fiber,in}}10^{-\overline{\mathrm{IL}}_{\text{fiber-chip}}(\lambda_p)/10}$ and $P_{\mathrm{comb,out}}=\epsilon P_{\mathrm{in}}$. The four calibration spectra are measured on the same OSA scale, so the common absolute-power calibration offset cancels in their differences. The resulting $\overline L_{\mathrm{total}}(\lambda)$ therefore excludes this offset. The 6.23-dB instrument/interface calibration is applied once when reconstructing absolute comb-line powers from the OSA readings; it cancels in the paired CE ratio.

We separately define the total comb-output efficiency as
\begin{equation}
\mathrm{CE}_{\mathrm{total}}
=\frac{P_{\mathrm{comb}}+P_{0,\mathrm{out}}}
{P_{\mathrm{in}}},
\label{eq:total_output_efficiency}
\end{equation}
where $P_{0,\mathrm{out}}$ is the measured on-chip output
power at the pump frequency, calibrated using the same
procedure. This quantity includes the measured pump-frequency
output and is reported separately from the pump-excluded CE.
No pump-frequency contribution is inferred from an ideal
soliton-envelope fit.

\subsection{Uncertainty}
We obtain $u_{\mathrm{off}}$ by propagating the variation in the off-resonance reference power from ten repeated characterizations to the CE. We use the mean loss curve to calculate the reported CE and take $u_{\mathrm{on}}$ as the standard deviation of the CE values recalculated with the five individual loss curves. We combine these two independent contributions as

\begin{equation}
 u_c(\epsilon)=\sqrt{u_{\mathrm{off}}^2+u_{\mathrm{on}}^2}.
\label{eq:uc}
\end{equation}
The main-article error bars are combined standard uncertainties ($k=1$). Figure~\ref{fig:S2}(f) shows the two contributions to the CE variance near a pump wavelength of 1571.5~nm.

The calibration assumes unit end-mirror reflectivity. A lower reflectivity would underestimate the incident pump power and overestimate CE. By contrast, collected reflections from the input facet can increase the measured reference power and underestimate CE. In the present devices, the facets are uncoated, so residual reflections can contribute to the off-resonance reference measurement. Both biases are difficult to quantify with the present calibration. To better quantify these effects, using facets with anti-reflection coatings and a reference device with two ports but only the input grating could improve the calibration accuracy.

\section{Dispersive-wave emission}
\label{sec:DW}
Figure~\ref{fig:S3}(a,b) shows the measured integrated dispersion and polynomial fits. The dissipative Kerr soliton (DKS) device has a grating chirp rate of 0.2~nm/\textmu m and is pumped at 1561.3~nm, with $D_2/2\pi=81.4$~MHz and $D_3/2\pi=-15.0$~MHz. The dark-pulse device has a chirp rate of 0.1~nm/\textmu m and is pumped at 1564.2~nm, with $D_2/2\pi=-55.0$~MHz and $D_3/2\pi=-20.9$~MHz. The corresponding loaded linewidths are $\kappa/2\pi=75.6$ and 157.6~MHz, respectively. Higher-order dispersion supports the dispersive-wave features in the corresponding spectra [Fig.~\ref{fig:S3}(c,d)]~\cite{Brasch2016PhotonicRadiation}.

The comb spectra for DKS and dark-pulse states are recorded at on-chip pump powers of 254.7 and 251.2~mW, respectively. Using the output-loss calibration in Section~\ref{sec:calibration}, we identify 11 and 12 non-pump lines above 1~mW on-chip. The inset of Fig.~\ref{fig:S3}(d) shows the low intensity noise of the dark-pulse state.

\section{FP mean-field model and analytical estimates}
\label{sec:model}
\subsection{FP Lugiato--Lefever equation}
We use the FP Lugiato--Lefever equation (FP-LLE) \cite{Cole2018}. The auxiliary field is periodic on the unfolded cavity coordinate $\theta\in[-\pi,\pi)$, with $\psi=\sum_\mu a_\mu e^{i\mu\theta}$ and $\langle|\psi|^2\rangle=(2\pi)^{-1}\int_{-\pi}^{\pi}|\psi|^2d\theta$. Mode $\mu=0$ is the pumped mode. We use the normalized time $T=\kappa_p t/2$, where $t$ is physical time and $\kappa_p$ is the loaded linewidth at the pumped mode. It corresponds to $\kappa$ evaluated at the pump in Section~\ref{sec:DW}. The normalized equation is
\begin{equation}
\begin{aligned}
 \frac{\partial\psi}{\partial T}={}&F-(1+i\alpha)\psi-i\widehat{\mathcal D}\psi\\
 &+i\left(|\psi|^2+2\langle|\psi|^2\rangle\right)\psi.
\end{aligned}
\label{eq:FPLLE}
\end{equation}
The normalized detuning is $\alpha=2(\omega_0-\omega_p)/\kappa_p$, where $\omega_0$ and $\omega_p$ are the cold-cavity resonance and pump angular frequencies. Throughout, $\kappa_p$ denotes the loaded linewidth of the pumped resonance ($\mu=0$), and $\eta=\kappa_{1,0}/\kappa_p$ is the corresponding collected-port loading factor. The operator $\widehat{\mathcal D}$ multiplies mode $\mu$ by $2D_{\mathrm{int}}(\mu)/\kappa_p$, with $D_{\mathrm{int}}(\mu)=\omega_\mu-\omega_0-D_1\mu$ and $D_1=2\pi f_{\mathrm{FSR}}$. The average-intensity term accounts for cross-phase modulation between counter-propagating fields. For the design and scaling calculations, we assume mode-independent loss and coupling, with $\kappa_\mu=\kappa_p$ and $\kappa_{1,\mu}=\kappa_{1,0}$. In the ideal single-ended cavity, $\kappa_p=\kappa_{\mathrm{I}}+\kappa_1$, with intrinsic loss $\kappa_{\mathrm{I}}$ and coupling to the collected port $\kappa_{1}$.

The pump normalization is
\begin{equation}
\begin{aligned}
 F^2&=\frac{P_{\mathrm{in}}}{P_{\mathrm{th}}}, &
 P_{\mathrm{th}}&=\frac{\hbar\omega_p\kappa_p^2}{8g\eta},\\
 \eta&=\frac{\kappa_{1,0}}{\kappa_p}, &
 g&=\frac{\hbar\omega_p^2cn_2}{n_g^2V_{\mathrm{eff}}}.
\end{aligned}
\label{eq:normalization}
\end{equation}
Here $V_{\mathrm{eff}}=A_{\mathrm{eff}}c/(n_g f_{\mathrm{FSR}})$ is the effective mode volume, $A_{\mathrm{eff}}$ is the effective mode area and $n_2$ is the Kerr coefficient. The loading factor also satisfies $\eta=Q_{\mathrm{L},p}/Q_{\mathrm{c},p}$, the ratio of the loaded and input--output coupling quality factors at the pump. The non-pump output powers are
\begin{equation}
 P_{\mu,\mathrm{out}}=4\eta P_{\mathrm{th}}\frac{\kappa_{1,\mu}}{\kappa_p}|a_\mu|^2,\qquad\mu\ne0.
\label{eq:port}
\end{equation}

The pump-excluded comb output power and conversion efficiency
are
\begin{equation}
P_{\mathrm{comb}}
=\sum_{\mu\ne 0}P_{\mu,\mathrm{out}},
\qquad
\mathrm{CE}\equiv\epsilon
=\frac{P_{\mathrm{comb}}}{P_{\mathrm{in}}}.
\label{eq:comb_power_ce}
\end{equation}
These definitions are used for the numerical design maps
and the experimental comparison.

\begin{figure*}[t]\centering\includegraphics[width=\linewidth]{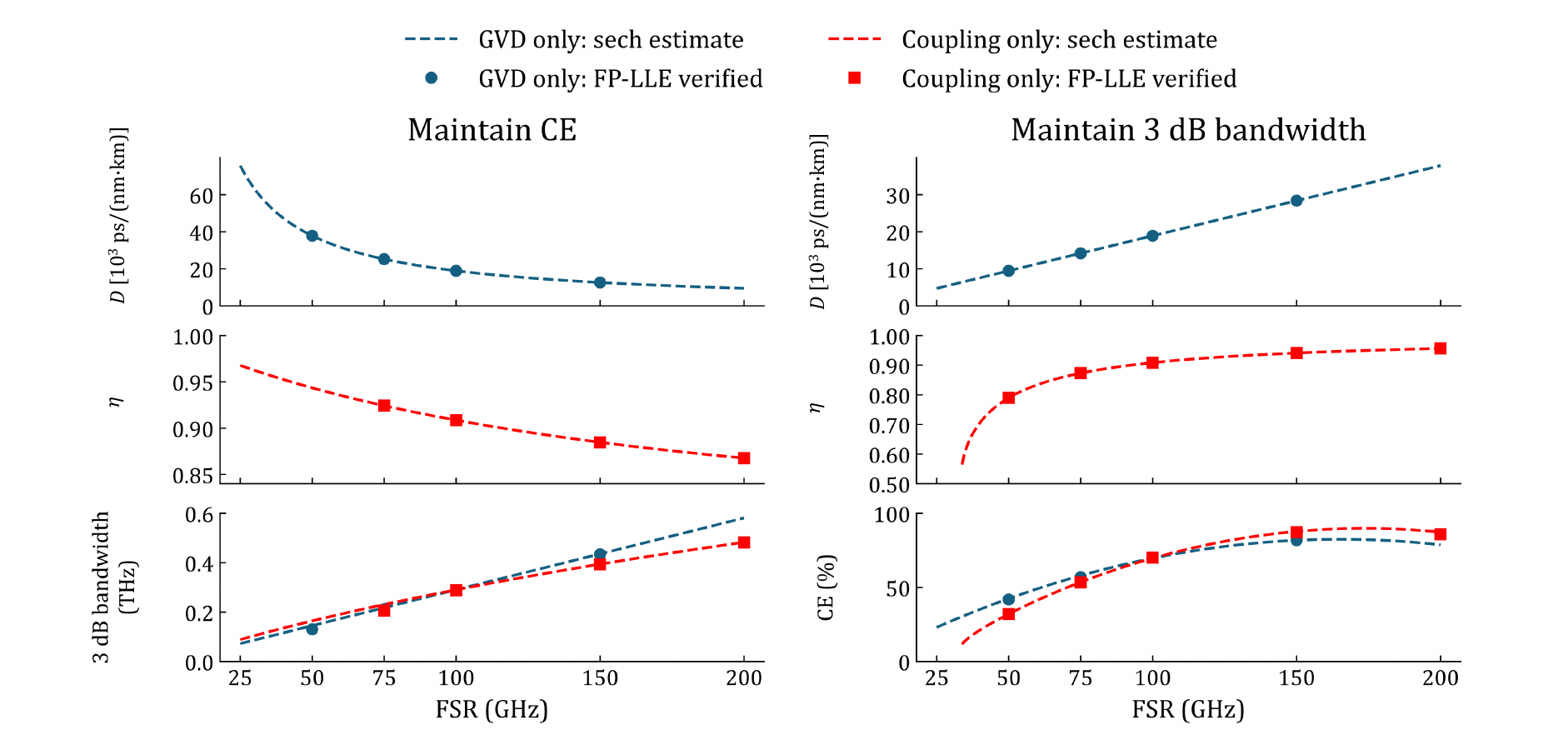}
\caption{Scaling analysis of the CBG--FP soliton microcombs at fixed on-chip pump power. (Left) Independent variation of $D$ (top) or loading factor $\eta$ (middle) to maintain constant CE, with the resulting 3-dB bandwidth at the bottom. (Right) Independent variation of $D$ (top) or loading factor $\eta$ (middle) to maintain constant 3-dB bandwidth, with the resulting CE at the bottom. Dashed curves show analytical estimates. Filled markers denote designs with verified numerical FP-LLE solutions.}
\label{fig:S4}
\end{figure*}

\subsection{Numerical design maps}
The reference parameters are $\lambda_p=1571.5$~nm, $f_{\mathrm{FSR}}=97.25$~GHz, $n_g=1.894$, $A_{\mathrm{eff}}=1.57$~\textmu m$^2$, $n_2=2.4\times10^{-19}$~m$^2$/W and $Q_{\mathrm{I},p}=10.2\times10^6$. For the design map, we sweep the pump-mode loading factor $\eta$ from 0.14 to 0.93 and the anomalous cavity dispersion parameter $D$ from 80 to 25,000~ps/(nm$\cdot$km). Only second-order dispersion is included, so $D_{\mathrm{int}}(\mu)=D_2\mu^2/2$. We model an ideal single-ended cavity, with all external coupling through the input--output mirror and zero end-mirror leakage. We propagate ~\eqref{eq:FPLLE} using a Fourier split-step method, starting from a single-soliton seed as in Ref.~\cite{Helgason2023SurpassingMicrocombs}. We vary the drive and detuning to find stationary single-pulse solutions. For each dispersion--loading-factor pair, Fig.~4(a) of the main article reports the highest pump-excluded CE.

\subsection{Sech-envelope approximation}
For the analytical estimates, we define $d=D_2/\kappa_p$,
where $\kappa_p$ is the loaded linewidth at the pumped resonance. Following Ref.~\cite{Kondratiev2023AnalysisScheme}, we approximate the single-soliton spectral amplitude by
\begin{equation}
 a_\mu^{(s)}\simeq\sqrt{d/2}\,\mathrm{sech}\!\left(\frac{\pi\mu}{2}\sqrt{d/\zeta}\right)e^{i\varphi_s}.
\label{eq:sech}
\end{equation}
For the DKS approximation, $d>0$, and $\varphi_s$ is the soliton phase. The effective detuning $\zeta=\alpha-2\langle|\psi|^2\rangle$ accounts for the cross-phase shift from the counter-propagating field. For mode-independent loss and coupling, the CE from the non-pump lines and the full 3-dB spectral width are
\begin{align}
 \epsilon_{\mathrm{sech}}&\simeq\frac{4\eta^2}{F^2}\left(\frac{2}{\pi}\sqrt{d\zeta}-\frac d2\right),
\label{eq:sechCE}\\
 \zeta_{\max}&\simeq\frac{\pi^2F^2}{8},\notag\\
 B_{3\mathrm{dB}}&\simeq\frac{4\,\mathrm{arcosh}\sqrt2}{\pi}
 f_{\mathrm{FSR}}\sqrt{\zeta/d}.\label{eq:bandwidth}
\end{align}

The term $-d/2$ in \eqref{eq:sechCE} excludes the central
component of the ideal soliton envelope. The expression
therefore estimates the power in the non-pump lines
without reconstructing the actual pump-frequency output.
The latter also contains the continuous-wave background
and its coherent interference with the soliton field.
These estimates assume a localized sech-like pulse,
a separable continuous-wave background, and second-order
anomalous dispersion. Raman and thermal dynamics are
omitted from this model.

\begin{table*}[t]
\centering\small
\setlength{\tabcolsep}{3pt}
\renewcommand{\arraystretch}{1.0}
\caption{Pump-to-comb conversion efficiency, on-chip comb power, and approximate 20-dB spectral span of the soliton microcombs compared in Fig.~4(c) of the main article. PhCR denotes a photonic-crystal resonator and SIL denotes self-injection locking.}\label{tab:benchmark}
\begin{tabular}{p{0.32\textwidth}rrrp{0.13\textwidth}}
\toprule Architecture / condition&CE (\%)&$P_{\mathrm{comb}}$ (mW)&Span (nm)&Source\\\midrule
Dual-mode ring & 24 & 36 & $486$ & \cite{Weng2022DualMode,Weng2022Erratum} \\
Overcoupled ring & 12.3$^{*}$ & 50.4 & $238$ & \cite{Jacobsen2025High-powerGeneration} \\
Overcoupled ring & 28.5$^{*}$ & 27.7 & $221$ & \cite{Jacobsen2025High-powerGeneration} \\
PhCR, SIL & 12.5$^{*}$ & 2.71 & $136$ & \cite{Ulanov2024Reflection} \\
Overcoupled ring & 20.2$^{*}$ & 0.6 & $47.5$ & \cite{Cui2023HighMicro-cavity} \\
Overcoupled ring & 6.7$^{*}$ & 0.8 & --- & \cite{Cui2023HighMicro-cavity} \\
Coupled rings & 51 & 2.6 & $109$ & \cite{Helgason2023SurpassingMicrocombs} \\
Coupled rings & 54.1 & 4.1 & --- & \cite{Helgason2023SurpassingMicrocombs} \\
Coupled rings & 63$^{*}$ & 8.9 & $177$ & \cite{Girardi2025Wafer} \\
Bidirectional PhCR & 65 & 26 & $44.1$ & \cite{Zang2025LaserResonator} \\
PhCR, optical links & 53$^{*}$ & 25.4 & $40.8$ & \cite{Pirmoradi2025Source} \\
CBG--FP & 7.1$^{*}$ & 29.2 & $19.4$ & \cite{Cheng2026Communication-readyMicroresonators} \\
Coupled rings & 8.3 & 10.5 & $306$ & \cite{Zhu2026Power-efficientMicroresonators} \\
Coupled rings & 5.3 & 15.4 & $431$ & \cite{Zhu2026Power-efficientMicroresonators} \\
Thin-SiN O-band rings & 41.6 & 11.5 & $21$ & \cite{Ji2026High-EfficiencyPlatform} \\
Mode-hybridized ring & 53$^{*}$ & 26.5 & $1000$ & \cite{liu2025breaking} \\
Dark-pulse ring & 31.8 & 209 & $70$ & \cite{Xue2017Efficiency} \\
Dark-pulse ring & 23.7 & 27.2 & $35$ & \cite{Fulop2018Dark} \\
Dark-pulse molecule & 51 & 15.3 & $60$ & \cite{Rebolledo2023Platicon} \\
Coupled rings & 69 & 43.5 & $80$ & \cite{Helgason2026OFC} \\
Dark-pulse ring & 34 & 93.3 & $35$ & \cite{Wang2017CLEO} \\
CBG--FP & 81.8 & 130 & $6.3$ & This work \\
CBG--FP & 62.5 & 235 & $8.8$ & This work \\
\bottomrule
\end{tabular}
\par\noindent $^{*}$The available sources do not explicitly specify whether the reported CE includes the pump-frequency line.
\end{table*}

\section{Scaling with FSR at fixed pump power}
\label{sec:scaling}

The choice of FSR changes the dispersion and coupling required to maintain conversion efficiency and comb power. Figure~\ref{fig:S4} compares analytical design paths for maintaining either pump-excluded CE or 3-dB bandwidth at a fixed on-chip pump power of approximately 154~mW, together with selected numerical FP-LLE solutions. The reference design has $f_{\mathrm{FSR},0}=100$~GHz, $\eta_0=0.9086$ and $D_0=1.893\times10^4$~ps/(nm$\cdot$km). We vary $D$ and $\eta$ separately, keeping the other at its reference value and fixing the pump wavelength, $A_{\mathrm{eff}}$, $n_2$, $n_g$ and $Q_{\mathrm{I},p}$. At fixed input pump power, maintaining CE also maintains the pump-excluded comb output power.

At the limiting detuning $\zeta_{\max}$, the sech-envelope approximation~\cite{Kondratiev2023AnalysisScheme} gives the efficiency and bandwidth directly in terms of the FSR, $D$ and loading factor:
\begin{align}
 \epsilon_{\mathrm{sech}}&\simeq 4\eta^2\left[\sqrt{\frac{K D f_{\mathrm{FSR}}}{\eta(1-\eta)}}-\frac{K D f_{\mathrm{FSR}}}{\eta(1-\eta)}\right],\label{eq:scaleEfficiency}\\
 B_{3\mathrm{dB}}&\simeq \operatorname{arcosh}(\sqrt{2})\sqrt{\frac{f_{\mathrm{FSR}}\eta(1-\eta)}{K D}}.\notag
\end{align}
Here $K=\pi\lambda_p^2 A_{\mathrm{eff}}/(8 n_2 Q_{\mathrm{i},p} P_{\mathrm{in}})$ is constant across the sweeps, and $D$ is expressed in SI units in these formulas. We convert $D$ from ps/(nm$\cdot$km) to SI via $1~\mathrm{ps}/(\mathrm{nm}\cdot\mathrm{km})=10^{-6}~\mathrm{s}/\mathrm{m}^2$.

At fixed $\eta=\eta_0$, the dispersion for constant CE varies inversely with FSR, while the dispersion for constant bandwidth varies linearly:
\begin{equation}
 D_{\mathrm{CE}}=D_0\frac{f_{\mathrm{FSR},0}}{f_{\mathrm{FSR}}},\qquad
 D_{\mathrm{BW}}=D_0\frac{f_{\mathrm{FSR}}}{f_{\mathrm{FSR},0}}.
\label{eq:scaleCE}
\end{equation}
At fixed $D=D_0$, we solve \eqref{eq:scaleEfficiency} for the loading factor that preserves the reference CE, following the branch through $\eta_0$. This loading factor decreases as the FSR increases. For constant bandwidth, the overcoupled branch gives
\begin{equation}
 \eta_{\mathrm{BW}}=\frac{1}{2}\left[1+\sqrt{1-4\eta_0(1-\eta_0)\frac{f_{\mathrm{FSR},0}}{f_{\mathrm{FSR}}}}\,\right].
\label{eq:scaleBW}
\end{equation}
The dashed curves in Fig.~\ref{fig:S4} follow these analytical estimates. Filled markers show verified stationary single-soliton solutions, with optimized detuning and 3-dB bandwidths extracted from $\mathrm{sech}^2$ fits to the spectra.

These relations provide design guidance in both directions
of FSR variation. At fixed $\eta$, maintaining CE requires
$D\propto f_{\mathrm{FSR}}^{-1}$: a smaller FSR requires
larger anomalous $D$, whereas a larger FSR permits smaller
$D$. Alternatively, at fixed $D$, the constant-CE branch
through the reference design requires higher $\eta$ as
the FSR decreases and lower $\eta$ as it increases.
Along the fixed-$\eta$, constant-CE path, the analytical
approximation predicts that the 3-dB bandwidth increases
with FSR. The choice of FSR therefore changes both the
required cavity design and the spectral coverage attainable
at a given efficiency.

\section{Comparison with reported soliton microcombs}
\label{sec:benchmark}

Table~\ref{tab:benchmark} compares conversion efficiency, on-chip comb power
and spectral span for reported microcombs operating with a
single DKS or a single dark pulse. The results of this work
use pump-excluded CE and the corresponding pump-excluded
output power. Literature values follow the definitions
available in the cited sources; entries whose pump-frequency
exclusion is unspecified are marked with an asterisk.
Our total comb-output efficiency is reported separately
in Section~5 of the main text and is not used as a comparison point.

The Span column gives the approximate 20-dB spectral span.
For our device, this is measured between the outermost
non-pump comb lines within 20~dB of the strongest non-pump
line. Literature spans are estimated from published
spectra where available; a dash indicates that no estimate
is available.

Our resonator reaches a peak pump-excluded CE of
$(81.8\pm1.1)\%$, with 130~mW of on-chip comb output.
At higher pump power, it delivers 235~mW at 62.5\% CE.
The corresponding 20-dB spectral spans are 6.3 and
8.8~nm, respectively. The measured peak CE is the highest
among the single-DKS microcombs included in this comparison.

\clearpage
\bibliography{si-references}